\pdfoutput=1
\documentclass[11pt,a4paper]{article}
\usepackage[T1]{fontenc}
\usepackage{lmodern}
\usepackage[a4paper,margin=23mm]{geometry}
\usepackage{amsmath,amssymb,booktabs,fancyvrb,graphicx,xcolor,needspace}
\usepackage[numbers,sort&compress]{natbib}
\usepackage[hidelinks]{hyperref}
\hypersetup{
  pdftitle={linkageaudit: Sampling-based audits of linked data for statistical analysis in R},
  pdfauthor={Murat Sariyar},
  pdfkeywords={record linkage, validation sampling, finite-population inference, R}
}
\newcommand{\pkg}[1]{\textsf{#1}}

\newcommand{\CohortSize}{1,613}
\newcommand{\ScreenedSize}{3,276}
\newcommand{\ReferenceGap}{+0.915}
\newcommand{\StrictGap}{-0.354}
\newcommand{\BroadGap}{+0.932}
\newcommand{\RuleSeparation}{0.02}
\newcommand{\CompleteSign}{94}
\newcommand{\CompleteWidth}{1.24}
\newcommand{\OpenWidth}{8.50}
\newcommand{\BudgetShare}{87}
\newcommand{\WaldCoverage}{53}
\newcommand{\ExactCoverage}{100}
\newcommand{\WaldWidth}{1.83}
\newcommand{\ExactWidth}{35.43}
\newcommand{\WidePackageSupport}{23}
\newcommand{\WideTargetedPackageSupport}{95}
\newcommand{\WideJointSupport}{88}
\newcommand{\NarrowJointSupport}{11}
\newcommand{\NarrowPackageBoth}{65}
\newcommand{\NarrowJointBoth}{5}
\newcommand{\DecisionReversals}{38}
\newcommand{\DecisionOpen}{2}
\newcommand{\DecisionCohorts}{40}
\newcommand{\SeparateChecks}{1,585}
\newcommand{\SharedChecksSaved}{185}
\newcommand{\ReuseSavingsPercent}{11.7}
\newcommand{\ReuseSupported}{50}
\newcommand{\HouseAuxError}{0.00107}
\newcommand{\HouseReviewError}{0.00244}
\newcommand{\ExcludedAwards}{1,663}
\newcommand{\ExcludedWithProposal}{1,136}
\newcommand{\MaskedCorrect}{1,500}
\newcommand{\MaskedProposed}{1,518}
\newcommand{\ForecastN}{445}
\newcommand{\ForecastPresent}{371}
\newcommand{\ForecastMissed}{50}
\newcommand{\ForecastProxy}{0.00038}
\newcommand{\ForecastTruth}{0.00030}
\newcommand{\ForecastMargin}{0.00782}
\newcommand{\ForecastBaseline}{0.15633}
\newcommand{\ForecastHybridRetain}{100}
\newcommand{\ForecastConcentrationOpen}{100}
\newcommand{\ForecastHybridWidth}{0.01412}
\newcommand{\ForecastConcentrationWidth}{0.02236}
\newcommand{\ForecastApproxEarlyRetain}{100}
\newcommand{\ForecastApproxEarlyCover}{99}
\newcommand{\ForecastApproxTargetedRetain}{100}
\newcommand{\ForecastApproxTargetedCover}{84}
\newcommand{\ForecastApproxAvailable}{89}
\newcommand{\ForecastTightProportional}{78}
\newcommand{\ForecastTightTargeted}{100}
\newcommand{\ExampleAudited}{+0.853}

\title{linkageaudit: Sampling-based audits of linked data for statistical analysis in R}
\author{Murat Sariyar\\[3pt]
\small School of Engineering and Computer Science,\\[-1pt]
\small Bern University of Applied Sciences, Biel/Bienne, Switzerland\\[-1pt]
\small \href{mailto:murat.sariyar@bfh.ch}{murat.sariyar@bfh.ch}}
\date{}

\begin{document}
\maketitle
\begin{abstract}
Linkage rules can match most records accurately and still reverse a
statistical conclusion if the records they miss are systematically
different. The R package \pkg{linkageaudit} draws a probability sample
from the source roster, including records without proposed links.
Independent verification yields an interval for the statistic of the
fully verified cohort. The same interval shows which linked estimates
agree with it within a stated margin. In 1,613 British procurement
awards, a strict rule had 99\% precision among proposed links, yet
the linked group difference was \StrictGap{} percentage points
compared with \ReferenceGap{} after verification. At 1,400 targeted
checks, \CompleteSign{} of 100 replays established a positive
difference with complete reviews. When an average of 47 outcomes
per draw were withheld, 68 replays still supported accuracy within
five points for the inclusive rule and all left the direction open.
Reusing outcomes for two analyses saved a median of \SharedChecksSaved{}
distinct checks compared with separate samples of 1,400 per analysis.
A congressional forecast study and simulations show when review can
support a provisional decision or establish that it should change.

\end{abstract}

\begin{center}
\end{center}

\section{Introduction}
A procurement analyst may want to know whether one type of public
authority awards a larger share of its contracts to young companies
than another. The notices name the suppliers, and a company register
provides incorporation dates. A rule that requires both name and
postcode agreement can make few false assignments. If it misses young
companies more often in one buyer group, the observed difference
can point in the wrong direction. In our procurement data, this
happens even when nearly all proposed links are correct.

\pkg{linkageaudit} uses a sample from the source roster, including
records for which the rule offers no match. Reviewers seek the target
ID and the outcome independently of the candidate links. The audit
estimates the intended cohort statistic and uses its interval to answer
two questions. Is the linked result accurate within a margin that
matters to the analyst? Does the verified cohort support the underlying
conclusion? A linked contrast can pass a five-point accuracy check
while the cohort interval still includes zero. The distinction affects
whether more checks would be useful and which outcomes need to be
resolved.

Precision and recall characterise linkage errors \cite{harron}.
\pkg{RecordLinkage} helps construct and assess links, and
\pkg{ER-Evaluation} estimates linkage performance from weighted
reference samples \cite{recordlinkage,erevaluation}. Dasylva uses
clerical review of a probability sample of record pairs to estimate
a finite-population association \cite{dasylva}. \pkg{linkageaudit}
draws source records so that missed links can contribute directly
to the analysis. It uses the verified fields to compare several
linked estimates against a common cohort target. One sample can also
serve several targets that require the same verified outcomes. The
estimation uses standard survey methods and optional allocations
from \pkg{optimall} \cite{survey,optimall}. Packages such as
\pkg{postlink} can adjust linked analyses under explicit models
of linkage errors when source-record review is difficult
\cite{postlink}.

\section{Sampling and verifying source records}

\subsection{Source roster and verification}
The input has one row per source record. It gives the group, fields needed
for analysis and at most one proposed match per rule. All rules use the same
target ID system. For example, several awards may refer to the same company.
The shared review sheet shows source IDs and withholds the proposals.
Reviewers use independent information to verify the target and the outcome.
Confirming absence of a match requires a search beyond the proposals.
When a supplier is identified but its incorporation date remains
unknown, the audit records the outcome as open.

\begin{figure}[htbp]
\centering
\includegraphics[width=\linewidth]{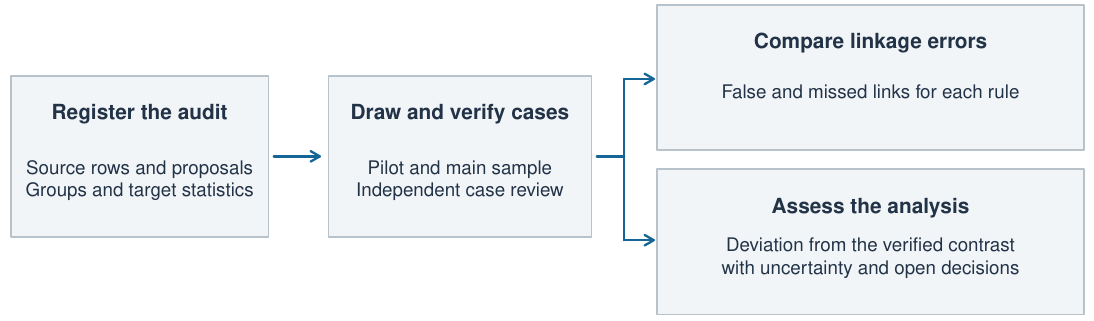}
\caption{Candidate links and source records enter one review. The same
verified fields can support assessments of several linkage rules or
several analyses.}
\label{fig:software}
\end{figure}

\texttt{audit\_pilot()} selects a first wave in each sampling stratum.
\texttt{audit\_plan()} allocates the remaining budget by stratum size or
uses the pilot to target strata that are more informative about the
statistic. \texttt{audit\_draw()} then samples the remaining records without
replacement within strata. The analyst exports forms with
\texttt{audit\_sheet()} and imports them with \texttt{audit\_read()}, which
checks the returned IDs (Fig.~\ref{fig:software}).

\subsection{Cohort estimates and analysis margins}
Let \(y_i\) be the value that would be available after verification.
The target is \(\theta=\sum_{i=1}^{N}w_i y_i\), where \(w_i\) are known
weights. For a difference between group means, awards in one group have
positive weights and those in the other have negative weights. Fix a
provisional value \(a_i\) before review. The estimate starts with the
weighted sum of these values and corrects it using the verified
differences \(y_i-a_i\). Let \(P\) be the set of pilot cases and \(S_h\) the second-wave
sample of \(m_h\) out of \(M_h\) remaining records in stratum \(h\).
When all sampled outcomes are verified, the estimator is
\[
\widehat\theta=\sum_{i=1}^{N}w_i a_i+
  \sum_{i\in P}w_i(y_i-a_i)+
  \sum_{h:M_h>0} \frac{M_h}{m_h}\sum_{i\in S_h}w_i(y_i-a_i).
\]
The pilot contributes its correction exactly. Conditional on the pilot
and the allocation, each remaining record in stratum \(h\) has inclusion
probability \(m_h/M_h\). If all sampled outcomes are verified and each
nonempty stratum is sampled, the expansion weights recover the remaining
correction totals in expectation. Provisional values can improve precision
when they track verified outcomes, and the pilot can direct more checks
to strata with variable corrections.

For binary outcomes and constant weights within strata, the package
inverts hypergeometric tails to bound the stratum counts. With open
reviews it takes bounds that cover all feasible completions of the
sample. This procedure uses the values recorded as verified and
allows the unresolved outcomes to depend on the true outcome
(Appendix~\ref{app:binary}). The interval describes uncertainty
about a fixed roster under the sampling design.

For a fixed linked-file statistic \(t_r\), a cohort interval
\([L,U]\) gives the deviation interval \([t_r-U,t_r-L]\). With a
margin \(\delta\), the audit supports accuracy if the interval lies
within \([-\delta,\delta]\) and supports a material deviation if
the two intervals are disjoint. Partial overlap leaves the accuracy
claim open. To support a positive contrast in the cohort itself,
\(L\) must exceed zero. The same coverage event for \(\theta\)
covers all the individual deviations \(t_r-\theta\). For distinct
targets, the audit allocates the error probability across targets
(Appendix~\ref{app:binary}).

\texttt{audit\_compare()} reports these deviations alongside false and
missed link rates and their denominators. One wrong assignment can
contribute to both error counts. Other audit targets include contrasts
in forecast loss, regression coefficients and comparisons of releases
under a specified inference rule.

\section{Which procurement conclusions survive review?}
We compare central and sub-central buyers on the share of awards to
companies incorporated less than five years before the award. The
analysis uses active, single-supplier awards published by Find a Tender
from March to December 2025 \cite{tender}. Among the \ScreenedSize{}
screened awards, \CohortSize{} have a usable company number and
incorporation date in the 7 December 2026 Companies House snapshot
\cite{companies}. Each award has equal weight within its group. The
contrast subtracts the central buyers' share from the sub-central share.
Appendix~\ref{app:procurement} describes the eligibility screen and matching rules.

We hide the company number when building three sets of proposed links.
The strict rule requires a unique normalised name and postcode match.
The name rule also accepts a unique exact name without postcode agreement.
The inclusive rule adds unambiguous approximate name matches within
postcodes. Each rule computes its contrast on its own linked awards with
outcomes. For the audit, we take the name rule's outcome where available
and use the observed group mean otherwise. A separate reference based on
the company numbers gives a verified contrast of \ReferenceGap{}
percentage points. In each replay we use it to supply verified values
for the sampled awards and to evaluate the resulting audit against the
full cohort.

The strict rule has the highest precision, but the linked contrast is
\StrictGap{} points and the verified cohort contrast is \ReferenceGap{}
points. The sign already reverses when we calculate the verified contrast
on just the awards that the strict rule retains. Substituting the proposed
suppliers shifts it further. Table~\ref{tab:contrast-components} uses those
two steps to distinguish the effect of selection from the effect of wrong
assignments. The inclusive rule gives \BroadGap{} points and has the best F1 in all
replays. The audit shows how closely its linked result agrees with the
cohort statistic and whether the cohort difference is positive.

\begin{table}[htbp]
\centering\small
\setlength{\tabcolsep}{3pt}
\caption{Census contrasts in percentage points. Selection is the verified contrast among accepted awards minus the verified contrast over all awards. Assignment is the linked contrast minus the verified contrast among those same accepted awards.}
\label{tab:contrast-components}
\begin{tabular}{lrrrrr}
\toprule
Rule & All awards & Accepted, verified & Accepted, linked & Selection & Assignment \\
\midrule
Strict & +0.915 & -0.250 & -0.354 & -1.165 & -0.104 \\
Name & +0.915 & +1.043 & +0.954 & +0.128 & -0.089 \\
Inclusive & +0.915 & +1.020 & +0.932 & +0.105 & -0.087 \\
\bottomrule
\end{tabular}

\end{table}

The separate reference covers 41.9\% of screened central awards and 52.3\% of screened sub-central
awards. The inclusive rule also proposes matches for \ExcludedWithProposal{}
of the \ExcludedAwards{} excluded awards. Evaluating those proposals
requires evidence beyond the available reference. For comparison, among
eligible awards with the company number hidden, \MaskedCorrect{} of the
\MaskedProposed{} inclusive proposals are correct.

\subsection{Accuracy and direction in a two-wave audit}
\begin{Verbatim}[fontsize=\small,frame=single,framerule=.35pt,framesep=5pt,rulecolor=\color{black!24}]
target <- audit_target(
  "young", "aux_young", c(0, 1), tolerance = .02,
  contrast = c(central = -1, subcentral = 1), binary = TRUE
)
cohort <- audit_linkage(
  awards, proposals, target, outcomes = list(young = outcomes),
  missing_outcomes = "complete_case"
)
\end{Verbatim}

The analyst imports the completed pilot form before allocating the main
sample. A second set of blank and returned forms records the remaining
checks in the 1,400-award budget. Those checks and the pilot contribute
to the estimate used for all three rules.
\Needspace{13\baselineskip}
\begin{Verbatim}[fontsize=\small,frame=single,framerule=.35pt,framesep=5pt,rulecolor=\color{black!24}]
set.seed(95001)
pilot <- audit_pilot(cohort, per_stratum = 5)
invisible(audit_sheet(pilot, "pilot-blank.csv"))
checked <- audit_read(pilot, "pilot-verified.csv")
plan <- audit_plan(checked, budget = 1400)
set.seed(96001)
draw <- audit_draw(plan)
invisible(audit_sheet(draw, "main-blank.csv"))
review <- audit_read(draw, "main-verified.csv")
fit <- audit_estimate(review, material_change = .01,
                      simultaneous = FALSE)
audit_compare(fit)$analysis
\end{Verbatim}
In the code, \texttt{tolerance} sets the planner's precision goal, while
\texttt{material\_change} sets the one-point margin for judging the linked
contrasts. This draw estimates a cohort contrast of \ExampleAudited{}
percentage points. The deviation intervals for the name and inclusive
rules lie inside the margin. The strict rule's interval crosses its
lower edge, so that rule's assessment stays open. All three intervals
are translations of the same cohort interval (Table~\ref{tab:example}).

\begin{table}[htbp]
\centering\small
\setlength{\tabcolsep}{4pt}
\caption{Procurement results. F1 comes from the full reference. The contrast uses each rule's linked records. The deviation is this contrast minus the audited contrast from one draw of 1,400 awards. Contrasts, deviations and interval limits are in percentage points.}
\label{tab:example}
\begin{tabular}{lrrrrl}
\toprule
Rule & F1 & Contrast & Deviation & 95\% interval & Decision \\
\midrule
Strict & 0.869 & -0.354 & -1.207 & [-2.26, -0.85] & Open \\
Name & 0.952 & +0.954 & +0.101 & [-0.96, 0.45] & Within margin \\
Inclusive & 0.958 & +0.932 & +0.080 & [-0.98, 0.43] & Within margin \\
\bottomrule
\end{tabular}

\end{table}

Accuracy and direction are distinct questions. With 1,000 targeted checks,
\WideTargetedPackageSupport{} of 100 replays support the inclusive rule
within five percentage points. The cohort interval still spans zero
in every replay. At 1,400 checks (\BudgetShare\% of the eligible frame),
the direction stays open on all proportional draws. Targeted allocation
supports both a positive direction and one-point accuracy in
\NarrowPackageBoth{} of 100 replays, and \pkg{optimall} matches the
targeted result for direction. At lower tested budgets, no draw supports
both claims (Table~\ref{tab:procurement-decisions}).

\begin{table}[htbp]
\centering\small
\setlength{\tabcolsep}{4pt}
\caption{Decisions supported by \texttt{audit\_estimate()} in 100 procurement replays per budget and allocation. Accuracy requires the full interval for the inclusive rule's deviation to lie within the margin. Direction requires the lower bound for the cohort contrast to exceed zero. Checks include the pilot.}
\label{tab:procurement-decisions}
\begin{tabular}{rlrrrr}
\toprule
Checks & Allocation & Margin (pp) & Accuracy & Direction & Both \\
\midrule
1,000 & targeted & 5 & 95 & 0 & 0 \\
1,400 & proportional & 2 & 65 & 0 & 0 \\
1,400 & targeted & 2 & 94 & 94 & 94 \\
1,400 & targeted & 1 & 65 & 94 & 65 \\
\bottomrule
\end{tabular}

\end{table}

\subsection{What unresolved reviews cost}
We isolate the effect of unresolved outcomes by retaining the same
targeted draws and verified supplier IDs while withholding some
second-wave outcomes. Withholding is more frequent for young
suppliers (Appendix~\ref{app:procurement}). At 1,400 checks, an
average of 47.3 outcomes per draw are unresolved, about 3.4\% of
the reviewed awards. The median cohort interval grows from
\CompleteWidth{} to \OpenWidth{} points. With all sampled outcomes
verified, \CompleteSign{} of 100 draws establish a positive contrast.
With the simulated unresolved outcomes, all leave the direction
open. The five-point accuracy claim for the inclusive rule still
holds in 68 of those draws. At 1,000 checks, 95 draws support
that accuracy claim with complete reviews and one with open
outcomes (Table~\ref{tab:open-outcomes}).

\begin{table}[htbp]
\centering\small
\setlength{\tabcolsep}{5pt}
\caption{Sensitivity to unresolved outcomes on the same 100 targeted
draws per budget. Accuracy is evaluated for the inclusive rule. The
last four columns count replays supporting each claim. Widths are in
percentage points.}
\label{tab:open-outcomes}
\begin{tabular}{rrrrrrrr}\toprule
 & & \multicolumn{2}{c}{Median width (pp)} & \multicolumn{2}{c}{Accuracy within 5 pp} & \multicolumn{2}{c}{Positive direction} \\
\cmidrule(lr){3-4}\cmidrule(lr){5-6}\cmidrule(lr){7-8}
Checks & Mean open & Complete & Open & Complete & Open & Complete & Open \\\midrule
500 & 16.1 & 16.91 & 25.61 & 0 & 0 & 0 & 0 \\
1,000 & 33.2 & 5.36 & 13.72 & 95 & 1 & 0 & 0 \\
1,400 & 47.3 & 1.24 & 8.50 & 100 & 68 & 94 & 0 \\
\bottomrule\end{tabular}

\end{table}

At 250 targeted checks, the \pkg{survey} normal interval uses the
same difference estimate and weights. Its median width is \WaldWidth{}
points and it covers the reference in \WaldCoverage{} of 100 draws.
The package interval is wider at \ExactWidth{} points and covers
in \ExactCoverage{} draws. The comparison across budgets and
the joint count comparator for completed reviews appear in
Appendix~\ref{app:procurement}.

\subsection{One outcome for two analyses}
The overall share of awards to young companies and the group
difference use the same verified outcome. At 1,400 proportional
checks per target, shared and separate designs both support
five-point accuracy on both targets in all \ReuseSupported{}
replays. Separate draws cover a median of \SeparateChecks{} distinct
awards after deduplication. One shared draw covers 1,400 and
saves a median of \SharedChecksSaved{} checks, about
\ReuseSavingsPercent\% of the separate total. Both designs use
97.5\% intervals per target for at least 95\% joint coverage.
This comparison measures distinct records checked. The work
needed to verify them also depends on the available source
documents and which fields the analyses can share.

\section{When can review settle a forecast choice?}
The same verified outcome can also inform a choice between two fixed
forecasts. We predict whether voting members of the 118th US House appear
in a fixed Voteview roster for the 119th House
\cite{congresslegislators,voteview}. Matching on state and name misses
\ForecastMissed{} of the \ForecastPresent{} members identified by Bioguide
ID. Before checking that reference, we fix two forecasts. The baseline
assigns the historical continuation rate to everyone. The logistic model
uses previous House service, age and age squared. We would adopt it only
if it reduced mean squared probability error (Brier loss) by more than
5\% of the historical baseline loss of \ForecastBaseline{}, a margin of
\ForecastMargin{}.

For model and baseline probabilities \(p_i\) and \(q_i\), the two squared
losses contain the same \(y_i^2\) term. Subtracting the baseline loss gives
the coefficient \(2(q_i-p_i)\) on the verified outcome before averaging.
A check thus informs both forecasts and matters more where their
probabilities differ. The provisional and fully verified loss differences
are \ForecastProxy{} and \ForecastTruth{}, respectively. Under the stated
rule both favour the baseline. In the replay, \texttt{frame} holds the
fixed predictions and provisional outcomes. \texttt{review()} fills the
forms for sampled rows from the separate reference.

\Needspace{15\baselineskip}
\begin{Verbatim}[fontsize=\small,frame=single,framerule=.35pt,framesep=5pt,rulecolor=\color{black!24}]
brier <- audit_brier("loss_difference", "provisional", "model",
                     tolerance = delta, compare = "baseline",
                     outcome = "presence")
cohort <- audit_cohort(frame, brier)
set.seed(74501)
pilot <- review(audit_pilot(cohort, per_stratum = 5))
plan <- audit_plan(pilot, budget = 120, strategy = "proportional")
set.seed(75501)
checked <- review(audit_draw(plan))
hybrid <- audit_results(audit_estimate(checked))
concentration <- audit_results(
  audit_estimate(checked, weighted_bounds = "concentration")
)
\end{Verbatim}
Both methods use the first draw's point estimate of 0.00058.
Adoption requires a loss difference below \(-\delta=-0.00782\).
The hybrid interval \([-0.00686,0.00791]\) lies above the cutoff and
supports retaining the baseline. The concentration interval
\([-0.01201,0.01096]\) crosses it and leaves the choice open.

\subsection{Review budget and adoption margin}
At 120 proportional checks among \ForecastN{} members, the hybrid
interval supports retention in \ForecastHybridRetain{} of 100 replays.
The provisional result points to the same choice. In a post hoc
comparison on the same draws, the concentration bound alone leaves
all \ForecastConcentrationOpen{} decisions open. Both methods
cover the verified reference every time. The hybrid uses the binary
stratum counts to reduce the median width from
\ForecastConcentrationWidth{} to \ForecastHybridWidth{}.
At 80 proportional checks, the approximate \(t\) interval already
supports retention in all 100 replays and covers the reference
in \ForecastApproxEarlyCover{}. At 120 targeted checks its coverage
is \ForecastApproxTargetedCover{} of 100. The choice of interval
thus involves both coverage and what the interval establishes for
the adoption decision (Table~\ref{tab:forecast}).

\begin{table}[htbp]
\centering\small
\setlength{\tabcolsep}{4pt}
\caption{Forecast interval methods on the same 100 proportional draws per budget. Retention uses the primary minimum improvement of 5\% of historical baseline loss. Other decisions were open. At 40 checks the approximate \(t\) interval was available in \ForecastApproxAvailable{} replays.}
\label{tab:forecast}
\begin{tabular}{rrrrrrr}
\toprule
 & \multicolumn{3}{c}{Retain baseline} & \multicolumn{3}{c}{Cover reference} \\
\cmidrule(lr){2-4}\cmidrule(lr){5-7}
Cases & Hybrid & Concentration & Approx. $t$ & Hybrid & Concentration & Approx. $t$ \\
\midrule
40 & 0 & 0 & 36 & 100 & 100 & 88 \\
80 & 0 & 0 & 100 & 100 & 100 & 99 \\
120 & 100 & 0 & 100 & 100 & 100 & 99 \\
160 & 100 & 0 & 100 & 100 & 100 & 97 \\
220 & 100 & 25 & 100 & 100 & 100 & 97 \\
\bottomrule
\end{tabular}

\end{table}

A smaller adoption margin requires ruling out smaller improvements.
At 2.5\% of historical loss, the hybrid interval leaves the choice open
in all replays with 120 checks. At 220 checks it supports retention in
\ForecastTightProportional{} proportional and \ForecastTightTargeted{}
targeted replays. At 120 proportional checks the difference estimator has root mean
squared point error \HouseAuxError{} compared with \HouseReviewError{}
for review-only estimation. Both have the same realised widths and
retention decisions under the primary margin (Appendix~\ref{app:forecast}).

The provisional decision can also change after review. We simulate two
groups with different outcome probabilities and more missed positives in
the higher-probability group. At an adoption margin of 0.025 on the
Brier scale, provisional outcomes favour the baseline in all
\DecisionCohorts{} cohorts. The verified outcomes favour adoption in
all of them. At 240 checks the hybrid interval supports adoption in
\DecisionReversals{} cohorts and leaves \DecisionOpen{} open. The
complete-linkage control and other budgets are reported in Appendix~\ref{app:forecast}.

\section{Regression with incomplete linkage}

Regression adds a distinction between errors in assigned outcomes and
changes in which records enter the fit. With complete linkage and
exchangeable errors within blocks, Chipperfield’s correction rescales
deviations from each linked block mean using supplied linkage precision
\cite{chipperfield}. The package implements it in
\texttt{linkage\_weighted\_glm()}. When links are missing, an
\texttt{audit\_glm()} target can use independently verified outcomes for
sampled records with and without proposals.

We simulate 100 cohorts of 1,200 units per mechanism, with a binary
predictor, a block indicator and a logistic outcome. We compare the linked
fit, Chipperfield's correction with known block precision, and audits at
160 and 400 checks including the pilot. Each uses the same formula and
ridge parameter. We measure error against the fitted coefficient on the
verified full cohort (Appendix~\ref{app:regression}). Application of the correction requires a suitable
estimate of block precision.

\begin{table}[htbp]
\centering\small
\setlength{\tabcolsep}{4pt}
\caption{Mean absolute error in the binary predictor's log-odds coefficient across 100 cohorts per simulated mechanism. Audit columns indicate total checks including the pilot.}
\label{tab:regression}
\begin{tabular}{lrrrr}
\toprule
Mechanism & Linked fit & Chipperfield & Audit 160 & Audit 400 \\
\midrule
Wrong links within linkage blocks & 0.348 & 0.072 & 0.163 & 0.096 \\
Wrong links and random misses & 0.335 & 0.100 & 0.187 & 0.130 \\
Wrong links and selective misses & 0.870 & 0.715 & 0.172 & 0.104 \\
Selective misses only & 0.720 & 0.720 & 0.106 & 0.054 \\
Wrong links within predictor groups & $<0.001$ & 0.496 & 0.162 & 0.088 \\
\bottomrule
\end{tabular}

\end{table}

With complete linkage and exchangeable errors, Chipperfield's correction
has the smallest error in this comparison. With wrong links and
selective misses, its mean absolute error is 0.082 against the verified
coefficient for the accepted cases and 0.715 against the verified
full cohort. Reviewing 400 cases, including those without a proposal,
gives full-cohort error of 0.104. When wrong links exchange outcomes only
between units with the same predictor and block, the linked fit already
preserves the relevant totals. Rescaling within larger blocks can introduce
error (Table~\ref{tab:regression}).

Comparing the verified full and accepted cohorts isolates the effect of
selection. On the accepted records, replacing verified outcomes with
linked outcomes isolates assignment (Fig.~\ref{fig:regression-shifts}).
Wrong assignments explain most of the downward shift under random
misses. Selection explains most of it under selective misses. With
selective misses alone, improving assignments among the same accepted
records leaves the selection effect in place.

\section{Discussion}
An audit budget buys an opportunity to verify records. Its value
depends on which outcomes the reviewer can recover and what the
analysis needs to establish. In procurement, a five-point margin
can be met even when the direction of the contrast remains open.
A relatively small share of selectively unresolved outcomes can
remove evidence about the direction without defeating that looser
accuracy claim. In the forecast example, the same review supports
retaining the baseline under one adoption margin and can leave
the choice open under a tighter one.

A roster that includes missed links gives reviewers a way to
measure selection effects. Evidence gathered independently of
the proposals allows them to assess assignment errors. When
several analyses use the same verified outcomes, the same checks
can reduce the number of distinct cases to review. These gains
apply to the cohort that can actually be assessed. A reference
limited to eligible awards cannot establish accuracy in excluded
cases. The empirical replays vary the review draws within fixed
cohorts, and the simulated unresolved reviews represent one
selective mechanism. Estimating verification effort and attainable
precision in another setting requires evidence about the
availability of its reference fields.

\section*{Data and code availability}
The accompanying replication archive contains the GPL-3.0-only
\pkg{linkageaudit} 0.12.2 source tarball, prepared study inputs, source
checksums, scripts and reference tables. The original replays used
version 0.12.0 and the decision studies used version 0.12.1. From
the unpacked archive, \texttt{Rscript --vanilla reproduce.R NEW\_OUTPUT}
installs 0.12.2 in an isolated library and checks the reproduced
tables against the archived results, including a paired readout of
open and completed reviews. Rebuilding the procurement
screen from raw files requires the original downloads listed in
the replication guide. The installed \texttt{first-audit} vignette
illustrates the two-wave workflow with a synthetic employment-rate
contrast.

\section*{Use of AI-assisted tools}
OpenAI Codex assisted with software development, validation scripts
and manuscript preparation. The author is responsible for checking
the software, results and text.

\appendix
\section{Binary outcomes and unfinished reviews}
\label{app:binary}
After the pilot, let \(K_h\) be the unknown number of positives
among the \(M_h\) remaining records of stratum \(h\). The
second-wave positive count follows the hypergeometric distribution
with population size \(M_h\), positive count \(K_h\) and sample
size \(m_h\), conditional on the pilot and allocation. Inverting
the two tails with total error probability \(\alpha_h\) gives
an interval for \(K_h\). When \(\sum_h\alpha_h\leq\alpha\),
the union bound guarantees simultaneous coverage of the counts
with probability at least \(1-\alpha\). With a constant weight
\(w_h\) in each stratum, the audit bounds \(\sum_h w_h K_h\)
by minimising and maximising over these intervals. A negative
weight reverses which count endpoint gives the lower contribution.
For procurement, the weights are \(1/N_s\) for sub-central
awards and \(-1/N_c\) for central awards.

Open second-wave outcomes give a range for the sampled positive
count: from the confirmed positives to that count plus the number
still open. Inverting at these two endpoints encloses the intervals
for all feasible completed samples by monotonicity. The pilot
adds its known weighted contributions and the range of possible
contributions from any open pilot outcomes. The interval obtained
this way contains the interval that would have been reported had
the sampled outcomes been fully observed.

\paragraph{Accuracy claims for several rules.}
On the event that \(\theta\in[L,U]\), the deviation of every
fixed linked estimate \(t_r\) lies in \([t_r-U,t_r-L]\). Any
accuracy or direction claim made only when the full interval
implies it holds on that same event. For \(J\) distinct targets,
intervals at levels \(1-\alpha_j\) cover jointly with probability
at least \(1-\sum_{j=1}^J\alpha_j\). This accounts for comparisons
across targets within the stated sampling plan.

\section{Procurement cohort and replay}
\label{app:procurement}
Of 59,981 award entries, \ScreenedSize{} are active awards with one supplier, a date from 1 March through 31 December 2025, and one of the two buyer classifications. The final frame contains 408 central and 1,205 sub-central awards. Eligibility requires a usable Companies House number and an incorporation date at or before the award date. The matcher searches the full snapshot by name and postcode, subject to the same date restriction. The published company number is kept separately for verification.

The name rule normalises punctuation, ampersands and selected legal suffixes. The strict rule also requires the postcode. The inclusive rule adds fuzzy comparison within postcode for unmatched cases, using a Python \texttt{SequenceMatcher} score of at least 0.88 and a lead of 0.05 over the second candidate. All rules use the same source frame.

Each of 100 repetitions uses the same stratified pilot for proportional,
targeted and \texttt{optimall} allocations. The budgets of 100, 250, 500,
1,000 and 1,400 include the pilot. The two closest linked contrasts differ
by \RuleSeparation{} percentage points. A rule is uniquely nearest
throughout $[L,U]$ if it is uniquely nearest at both endpoints.
At each margin (1, 2 or 5 points) we count rules whose entire deviation
interval lies inside the margin. Among supported rules we choose the
one retaining the most links. A positive direction requires $L>0$.
The full reference determines each rule's error, and sample-weighted
precision and recall determine F1 in the replays.

The \texttt{survey} comparator uses a one-stage finite-population correction for second-wave residuals. It adds the same auxiliary total and pilot contribution. Point estimates agree on every draw. For sensitivity to open outcomes, we independently withhold second-wave values with probability 0.30 for awards to young companies and 0.02 for other awards. The verified ID remains available. Both comparisons hold the draws and pilot fixed. The paired summary in Table~\ref{tab:open-outcomes} can be generated from the recorded draws with \texttt{decision/open-outcomes.R}.

\begin{figure}[htbp]
\centering
\includegraphics[width=\linewidth]{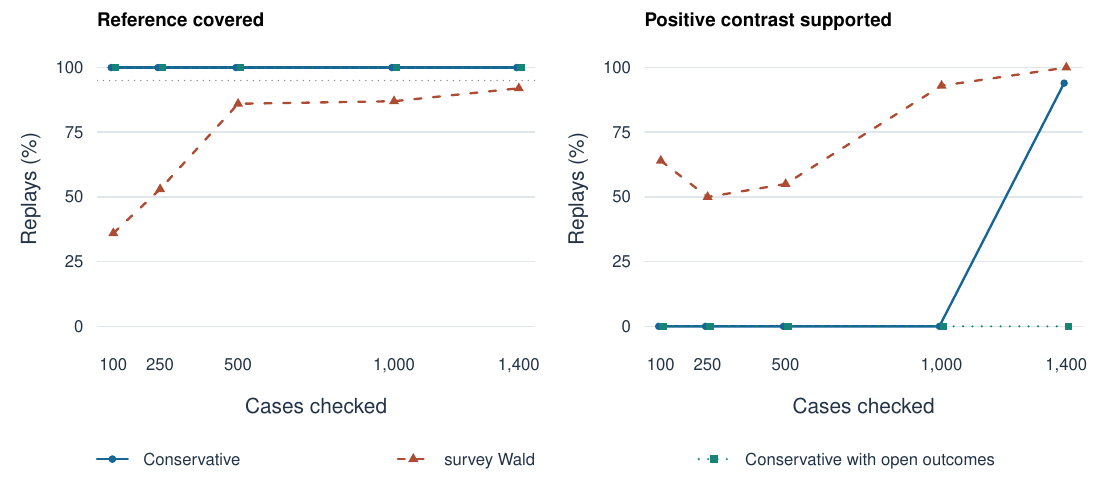}
\caption{Coverage of the verified cohort contrast and support for a
positive contrast over 100 replays at each targeted budget. The
comparisons use identical draws. The approximate normal interval
uses complete reviews.}
\label{fig:results}
\end{figure}

\paragraph{Scope of the verification frame.}
Of 974 central and 2,302 sub-central awards after the buyer and date
screens, 408 and 1,205 have the reference needed for this study.
Among the 1,663 excluded awards, 1,648 lack a usable company number
and 15 give a number absent from the snapshot. The postcode is
available for 1,547 excluded awards. The strict, name and inclusive
rules propose 696, 1,054 and 1,136 links respectively in the excluded
subset. Accuracy can be scored against the masked numbers in the
eligible subset. Evaluating excluded proposals needs additional evidence.

\paragraph{Shared and separate checks.}
Both designs compare the three rules for the overall young-company share
and for the group contrast. In 50 replays, proportional allocation
uses the same budget per target (500, 1,000 or 1,400 including the
pilot). One audit uses each verified binary outcome in both analyses.
Separate audits draw independently. We count their combined workload by
counting each checked ID once. At 1,000 checks per target, the separate
audits cover a median of 1,378 awards. Both analyses support the inclusive
rule in two shared replays and in none of the separate replays. At
1,400 checks per target both designs support it for both analyses in
all replays.

\paragraph{Joint count interval.}
This post hoc comparator uses the same draws with resolved outcomes.
Given the pilot, let $p_{\mathbf k}(\mathbf x)$ be the product
hypergeometric mass for second-wave counts $\mathbf x$ under remaining
stratum totals $\mathbf k$. Let $m(\mathbf x)$ be the product of
beta-binomial predictive masses with each parameter starting at $1/2$
and updated by the pilot positives and negatives. Under $\mathbf k$,
$m(\mathbf X)/p_{\mathbf k}(\mathbf X)$ has expectation at most one,
because summing $m$ over the support of $p_{\mathbf k}$ gives at most one.
Markov's inequality therefore gives conditional coverage at least .95
for the set of feasible vectors with ratio at most 20.

The contrast is the exact pilot contribution plus
$\sum_h w_h k_h$, with one weight $w_h$ per stratum. To bound it above,
write $c_h(k_h)=\log(m_h(x_h)/p_{k_h}(x_h))$ for feasible counts.
For any $\lambda\geq0$ the upper bound on the remaining contrast is
\[
 \lambda\log 20+\sum_h\max_{k_h}\{w_h k_h-\lambda c_h(k_h)\}.
\]
We minimise this expression numerically over a bounded range. Every
evaluated multiplier gives a valid outer bound. Negating the weights
gives the lower bound. This calculation is study code. Open reviews
are evaluated separately using the package interval.

\begin{figure}[htbp]
\centering
\includegraphics[width=\linewidth]{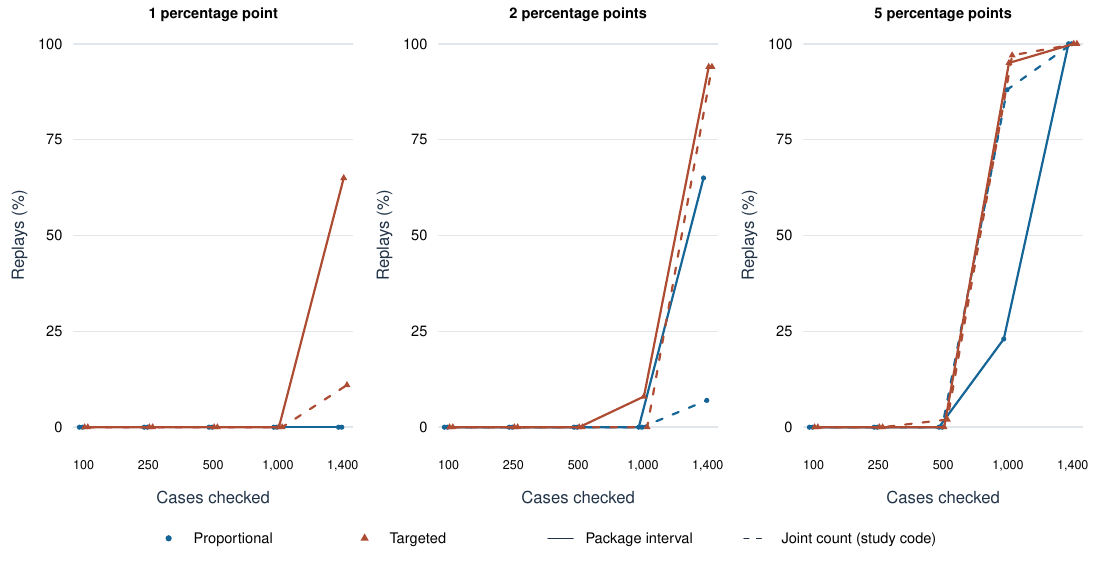}
\caption{Procurement replays in which the inclusive rule met the accuracy margin. Solid lines use \texttt{audit\_estimate()}. Dashed lines use the joint count interval from the study script. Both use the same fully resolved reviews, including the pilot.}
\label{fig:margin-decisions}
\end{figure}

A five-point margin and 1,000 proportional checks support at least
one rule in every replay. \WidePackageSupport{} support the inclusive
rule, which keeps the most links. In a post hoc comparison with the
same draws, the joint count interval from the study script supports it in
\WideJointSupport{} (Fig.~\ref{fig:margin-decisions}). Its advantage
depends on the claim. At 1,400 targeted checks and a one-point margin,
the joint interval supports accuracy in \NarrowJointSupport{} draws
and both accuracy and direction in \NarrowJointBoth{}. The package
supports both in \NarrowPackageBoth{}. Both intervals cover the
full-cohort reference in every replay.

\section{Forecast comparison and verification design}
\label{app:forecast}
The source roster covers voting seats of the 118th US House. The outcome
is presence in the frozen Voteview file for the 119th House, verified by
Bioguide ID. Presence in this snapshot can differ from election outcomes
or full-term service. Identical ID, name and state rows count once. Provisional
linkage requires a unique match on state, surname and first given-name
token after removing accents and nonletters. The strata cross proposed
presence with the sign of the difference between the two predicted
probabilities.

The pooled 115th-to-116th and 116th-to-117th transitions supply the historical continuation rate $q$ and the logistic forecast $p_i$. The latter uses prior House service, age and age squared, filling missing ages with the historical median. The replay freezes forecasts and the margin $\delta=0.05q(1-q)$ before checking test IDs. The margin is 5\% of the baseline training loss, with sensitivity checks at 2.5\% and 10\%.

For binary $y_i$, the difference of the two mean Brier losses is
\[
D = \frac{1}{N}\sum_i\big[(p_i-y_i)^2-(q-y_i)^2\big]
  = \frac{1}{N}\sum_i(p_i^2-q^2) + \sum_i \frac{2(q-p_i)}{N}y_i.
\]
The weighted part uses the article's difference estimator with provisional presence as $a_i$. A finite-population Hoeffding interval uses the range of possible weighted residuals in each stratum. The known outcomes and possible contributions of unverified rows cap this interval. A second interval uses hypergeometric inversion for the binary counts within strata. For a feasible count, assigning the unknown positives to the smallest or largest remaining weights gives the extreme weighted sums. Taking extrema over feasible counts and summing the stratum limits yields the projected interval. The hybrid intersects these two intervals, assigning half the error probability to each so that the union bound gives at least 95\% coverage under the design.

Each of 100 repetitions draws up to five cases per stratum for a shared pilot. The main draws for proportional and target-specific allocation use the same seed at each budget of 40, 80, 120, 160 and 220 cases including the pilot. Given $[L,U]$ for $D$, adopt if $U<-\delta$ and retain the baseline if $L\geq-\delta$. Leave the decision open in all other cases. Direct calculation and a census through the package agree on the complete-reference difference.

The post hoc interval comparison uses the same draws and primary margin. The concentration-only method spends the full error probability on the first bound. The approximate \(t\) interval uses the stratum variance estimates $v_h=M_h^2(1-m_h/M_h)s_h^2/m_h$, where $s_h^2$ is the sampled weighted-residual variance. It uses standard error $\sqrt{\sum_h v_h}$ and Satterthwaite degrees of freedom. If unreviewed rows remain and all the variance estimates vanish, the approximation is unavailable and the decision stays open. The comparison records availability, coverage of the fixed reference, median width among available intervals and decisions for both allocations.

At 80 proportional checks an approximate \(t\) interval supports
retention in \ForecastApproxEarlyRetain{} replays and covers the reference
in \ForecastApproxEarlyCover{} of 100. At 120 targeted checks the
corresponding counts are \ForecastApproxTargetedRetain{} and
\ForecastApproxTargetedCover{}. A decision can agree with the full
reference even when an interval misses the exact loss difference.

\paragraph{Forecasts with selective misses.}
Each of 40 cohorts has 300 cases per group. Fixed model probabilities
are .75 and .25 and the baseline is .50. Verified outcomes have
probabilities .8 and .2. The selective mechanism records true positives
as absent with probabilities .65 and .05. The control has complete
linkage on the same outcomes. The audit samples 120, 240 or 400 cases
including the pilot, using strata by group and provisional outcome. At
120 checks the hybrid interval supports adoption in 4 of 40 selective
cohorts and in 39 complete controls. At 240 the counts are 38 and 40,
and at 400 both are 40. Review-only and difference estimation give the
same decisions in these simulated cohorts.

\paragraph{Review-only estimation in the congressional case.}
We hold the original proportional draws, 5\% margin and hybrid bounds
fixed while changing the estimator. At 120 checks, root mean squared
point error is \HouseAuxError{} with the difference estimator and
\HouseReviewError{} with review-only estimation. At 220 checks the
respective errors are 0.00066 and 0.00148. Both estimators give the
same realised interval widths and retention decisions at these budgets.
In procurement the auxiliary value is constant within each stratum, so
it cancels under the second-wave expansion weights and the estimators
coincide to numerical precision.

\section{Simulated logistic regression}
\label{app:regression}
Each cohort has 600 units per block. The binary predictor has prevalence .35 in block A and .55 in block B. The outcome log-odds are \(-1.6+.4\mathbf 1\{\text{block B}\}+1.7x\). The complete mechanisms accept all links. Random misses retain links with probability .70. Selective misses retain them with probability .45 when \(x=y=1\), .76 when \(x=y=0\), and .92 otherwise. Except in the selective-misses-only setting, outcomes from approximately 20\% of accepted records in block A and 30\% in B are cycled among a randomly selected set. In the predictor-aligned case, this cycling takes place within block and predictor value.

The full-reference objective averages the binary logistic loss and adds \(0.05\sum_i\eta_i^2/(2N)\), with \(\eta_i\) the linear predictor. The linked fit and the linkage-error correction use the corresponding penalty on the accepted rows. The correction receives the exact realised precision by block. The audited regression uses the full source predictor matrix for the penalty. Review strata include linkage status, so audits can obtain outcomes from records with no proposed link. Each simulation has an independently optimised full-cohort reference and a separate reference for the accepted subset.

\begin{figure}[htbp]
\centering
\includegraphics[width=\linewidth]{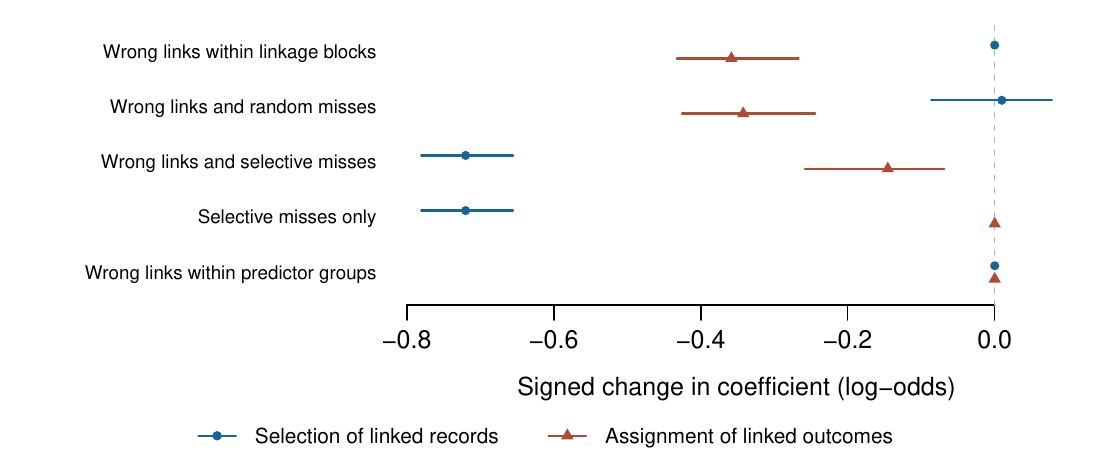}
\caption{Decomposition of the uncorrected regression error. Selection is the verified coefficient among accepted records minus the verified full-cohort coefficient. Assignment is the linked coefficient minus the verified coefficient among accepted records. Points are medians and bars span the 10th to 90th percentiles across 100 simulated cohorts.}
\label{fig:regression-shifts}
\end{figure}

\bibliographystyle{unsrtnat}
\begingroup\footnotesize
\setlength{\bibsep}{2pt plus 1pt}
\bibliography{references}

@article{harron,
  author={Harron, Katie and Doidge, James C. and Knight, Hannah E. and Gilbert, Ruth E. and Goldstein, Harvey and Cromwell, David A. and van der Meulen, Jan H.},
  title={A guide to evaluating linkage quality for the analysis of linked data},
  journal={International Journal of Epidemiology},
  year={2017}, volume={46}, number={5}, pages={1699--1710}, doi={10.1093/ije/dyx177}
}

@article{dasylva,
  author={Dasylva, Abel}, title={Design-based estimation with record-linked administrative files and a clerical review sample},
  journal={Journal of Official Statistics}, year={2018}, volume={34}, pages={41--54}, doi={10.1515/jos-2018-0003}
}

@article{recordlinkage,
  author={Sariyar, Murat and Borg, Andreas},
  title={The {RecordLinkage} package: Detecting errors in data},
  journal={The R Journal}, year={2010}, volume={2}, number={2}, pages={61--67}, doi={10.32614/RJ-2010-017}
}

@article{erevaluation,
  author={Binette, Olivier and Reiter, Jerome P.}, title={{ER-Evaluation}: End-to-end evaluation of entity resolution systems},
  journal={Journal of Open Source Software}, year={2023}, volume={8}, number={91},
  pages={5619}, doi={10.21105/joss.05619}
}

@article{optimall,
  author={Yang, Jasper B. and Lumley, Thomas and Shepherd, Bryan E. and Shaw, Pamela A.},
  title={Optimum allocation for adaptive multi-wave sampling in {R}: The {R} package \texttt{optimall}},
  journal={Journal of Statistical Software}, year={2025}, volume={114}, number={10},
  pages={1--31}, doi={10.18637/jss.v114.i10}
}

@article{survey,
  author={Lumley, Thomas}, title={Analysis of complex survey samples},
  journal={Journal of Statistical Software}, year={2004}, volume={9}, number={8}, pages={1--19},
  doi={10.18637/jss.v009.i08}
}

@misc{postlink,
  author={Bukke, Priyanjali and Kamat, Gauri and Cui, Jiahao and Gutman, Roee and Slawski, Martin},
  title={\texttt{postlink}: Post-linkage data analysis}, year={2026},
  howpublished={R package version 0.1.2, \url{https://CRAN.R-project.org/package=postlink}}
}

@article{chipperfield,
  author={Chipperfield, James}, title={A weighting approach to making inference with probabilistically linked data},
  journal={Statistica Neerlandica}, year={2019}, volume={73}, number={3}, pages={333--350},
  doi={10.1111/stan.12172}
}

@misc{tender,
  author={{UK Cabinet Office}}, title={{Find a Tender Service}: 2025 compiled contracting processes},
  year={2026}, howpublished={Open Contracting Partnership Data Registry, \url{https://data.open-contracting.org/en/publication/41}}
}

@misc{companies,
  author={{Companies House}}, title={{Free Company Data Product}, snapshot dated 7 {December} 2026},
  year={2026}, howpublished={\url{https://download.companieshouse.gov.uk/en_output.html}}
}

@misc{congresslegislators,
  author={{The United States Project}}, title={Members of the {United States Congress}, 1789--Present},
  year={2026}, howpublished={Pinned Congress Legislators revision in the replication archive, \url{https://github.com/unitedstates/congress-legislators}}
}

@misc{voteview,
  author={Lewis, Jeffrey B. and Poole, Keith and Rosenthal, Howard and Boche, Adam and Rudkin, Aaron and Sonnet, Luke},
  title={Voteview: Congressional Roll-Call Votes Database},
  year={2026}, howpublished={House member files for the 116th, 117th and 119th Congresses, \url{https://voteview.com/articles/data_help_members}}
}
\endgroup
\end{document}